\documentclass[a4paper,11pt]{article}
\usepackage{latexsym}
\usepackage{amssymb}
\usepackage{amsfonts}
\usepackage{amsmath}
\usepackage{indentfirst}
\usepackage{epsfig}
\usepackage{subcaption}

\usepackage{tikz}
\usetikzlibrary{decorations.pathreplacing}

\newtheorem{example}{Example}%[section]
\date{}
\author{A. Bernini\thanks{Dipartimento di Matematica e Informatica, Universit\`a degli Studi di Firenze, Viale
 G.B. Morgagni 65, 50134 Firenze, Italy. {\newline
 \tt \ antonio.bernini@unifi.it,\quad stefano.bilotta@unifi.it,\quad elisa.pergola@unifi.it}}
 \and S. Bilotta$^*$\and E. Pergola$^*$}

\title{A General Procedure for Pattern Avoidance\\ in Constrained $q$-ary Words}

\begin{document}

\maketitle

\begin{abstract}
In this paper we generalize the construction and the enumeration of a particular
pattern avoidance approach into a set of words defined in a $q$-ary alphabet. 
By means of \emph{jumping and marked succession rules},
we describe the growth of such words according to a selected letter which is more numerous than the total number of all the other letters in the $q$-ary alphabet. This approach provides a unified framework independently from the patterns to be avoided.
In this context the notion of non-overlapping words is mandatory to provide the results. From the succession rules we derive functional equations involving the generating functions. 
%\keywords{cross-bifix-free binary words \and pattern avoidance \and generation algorithm}
\end{abstract}

\section{Introduction}

The problem of detecting the occurrence of a given pattern in long sequences is relevant in several scientific and technological fields. For instance, in computer network security, pattern matching techniques are employed to identify anomalous sequences of events and possible intrusions \cite{FSV06,S}. Similarly, in computational biology, the analysis of genomic sequences over an alphabet such as \(\{A,G,C,T\}\) may require the identification of specific patterns and their occurrences \cite{Pevzner}. These applications motivate the study of both the construction and the enumeration of words avoiding prescribed patterns over a given alphabet.

Pattern avoidance is a well-established topic in combinatorics on words. Given an alphabet \(\Sigma\) and a set \(P\) of forbidden patterns, the problem consists in generating and enumerating all words over \(\Sigma\) that do not contain any element of \(P\) as a factor. In the absence of additional restrictions, the set of words avoiding a finite collection of patterns can be described through finite automata and regular languages, and its generating function can be obtained using classical techniques (see, e.g., \cite{FS,Stanley}). However, the problem becomes more challenging when the words are required to satisfy additional constraints on the number of occurrences of their symbols. In particular, global restrictions on symbol frequencies generally lead to non-regular languages, making the direct application of standard automata-based enumeration techniques insufficient.

An important class of forbidden patterns is related to cross-bifix-free (or non-overlapping) sets \cite{B}. Recall that a bifix is a word that is simultaneously a prefix and a suffix of a given word. A set of words is called cross-bifix-free if no non-empty proper prefix of any word in the set is a suffix of another word in the set. More generally, non-overlapping sets of words are characterized by the absence of overlaps between occurrences of their elements. These properties have been investigated in connection with the construction of codes and sequence synchronization, and provide useful structural conditions for studying pattern avoidance (see, e.g., \cite{BGPP}). We recall that, a word avoids a forbidden pattern if it does not contain it as a factor, that is, as a consecutive sequence of symbols.

The present work generalizes the contribution in \cite{BGPP}, where a constructive approach for generating and enumerating binary words having at least as many \(1\)'s as \(0\)'s and avoiding suitable forbidden patterns is introduced. In the present work and in \cite{BGPP} the enumeration is carried out according to the number of 1's rather than the length of the words which is more commonly done in the pattern avoidance context. The work \cite{BGPP} considered cross-bifix-free forbidden patterns with a specific restriction on their symbol frequencies, namely, patterns containing exactly one more \(1\) than \(0\). In the concluding remarks of \cite{BGPP}, several directions for further investigation were identified. In particular, it was suggested that subsequent developments should consider binary words avoiding different forbidden patterns, including cross-bifix-free (non-overlapping) patterns for which the number of occurrences of \(1\) is not necessarily equal to the number of occurrences of \(0\) plus one. The extension of the problem to words defined over an arbitrary alphabet was also identified as a further research direction. 

The present paper addresses these open questions by considering a finite non-overlapping set of forbidden patterns over an arbitrary \(q\)-ary alphabet. In particular, here we study the construction and enumeration of a class of words over an arbitrary \(q\)-ary alphabet
$\Sigma=\{0,1,\ldots,q-1\}$. For a word \(u\in\Sigma^*\) and a symbol \(a\in\Sigma\), let \(|u|_a\) denote the number of occurrences of \(a\) in \(u\). The length of \(u\) is denoted by \(|u|\), that is,
$|u|=\sum_{a\in\Sigma}|u|_a$.

The words under consideration satisfy a global restriction on the number of occurrences of one distinguished symbol, together with local restrictions induced by a finite set of forbidden patterns. Without loss of generality, we choose \(1\) as the distinguished symbol and consider words \(u\) satisfying
\[
|u|_1\geq \sum_{a\in\Sigma\setminus\{1\}}|u|_a.
\]
Furthermore, the words must avoid every pattern belonging to a finite non-overlapping set
\[
P=\{p_1,p_2,\ldots,p_m\},
\]
where each forbidden pattern \(p_\ell\) contains \(j_\ell\) occurrences of the symbol \(1\), and the difference between the number of occurrences of \(1\) and the total number of occurrences of all the other symbols is positive. More precisely,
\[
|p_\ell|_1=j_\ell,
\qquad
|p_\ell|_1-\sum_{a\in\Sigma\setminus\{1\}}|p_\ell|_a
=i_\ell\geq 1,
\quad \ell=1, \ldots, m.
\]

Words on a $q$-ary alphabet admit a natural interpretation in terms of lattice paths. Each occurrence of \(1\) can be represented by an up-step, whereas each occurrence of a symbol in \(\Sigma\setminus\{1\}\) corresponds to a down-step. Since the alphabet contains \(q-1\) symbols different from \(1\), the down-steps can be distinguished by \(q-1\) different colours. Under this representation, the condition on the words corresponds to require that the final height of the associated path to be positive. Thus, the objects considered in this paper can be viewed as coloured lattice paths subject to a final-height condition and additional restrictions induced by the forbidden patterns.

Our approach uses the concept of succession rules \cite{BDPP99} together with their extension of marked and jumping succession rules. They provide a constructive framework for describing combinatorial objects through the growth of the so-called  \emph{generating tree}. Each node of the tree represents an object, and its label determines the possible successors obtained by extending the object itself. In particular, marked succession rules allow additional information to be incorporated into the labels and propagated during the construction. This feature makes them particularly suitable for dealing with pattern-avoidance problems, where the construction of a new word must take into account both its global properties and the possible occurrence of forbidden factors. Succession rules can be used not only to describe the generation process but also to derive an enumerative results. In our work we introduce a suitable marked and jumping succession rule describing the growth of the generating tree and use it to derive the generating function for the class of words under consideration.

The paper is organized as follows. Section 2 introduces the notation and the combinatorial framework, taking into account some basilar concepts in \cite{BGPP}. Section 3 presents the generative and enumerative approach for the $q$-ary case taking into account $|p_\ell|_1-\sum_{a\in\Sigma\setminus\{1\}}|p_\ell|_a
=i_\ell= 1$. Section 4 develops the more general approach. Finally, Section 5 discusses the main results and possible directions for further research.

\section{Basic definitions, notation, and strategy}

In this paper, we frequently use a lattice path encoding the words over a $q$-ary alphabet $\Sigma$. More precisely, the symbol $1\in\Sigma$ is represented by an up (or rise) step ($U$), while each other symbol is represented by a coloured down step $D_r$, with $r=0,2,3,\ldots,q-1$. 

The aim of the present paper is the enumeration according to the number of $1$'s of the words in $\Sigma^*$ avoiding the patterns collected in a set $P$. We define $$F=\{ u \in \Sigma^* \mid u \text{ avoids each } p_{\ell} \in P  \textbf{ and } |u|_1\geq \sum_{a\in\Sigma\setminus\{1\}}|u|_a \}.$$

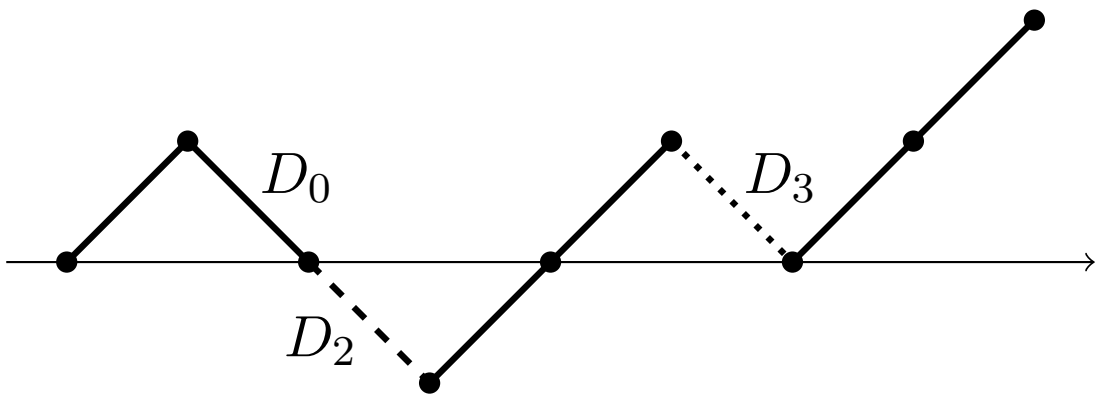
\begin{figure}[ht]
	\centering
	
	\begin{tikzpicture}[scale=.8]
		
		% asse x
		\draw[->] (-0.5,0) -- (8.5,0);
		
		% up steps
		\draw[very thick]
		(0,0)--(1,1);
		
		\draw[very thick]
		(3,-1)--(4,0)--(5,1);
		
		\draw[very thick]
		(6,0)--(7,1)--(8,2);
		
		\draw[very thick,black]
		(1,1)--(2,0);
		
		\draw[very thick,black,dashed]
		(2,0)--(3,-1);
		
		\draw[very thick,black,dotted]
		(5,1)--(6,0);
		
		\node at (1.9,0.7) {$D_0$};
		\node at (2.1,-0.65) {$D_2$};
		\node at (5.9,0.7) {$D_3$};
		
		% pallini
		\foreach \x/\y in {
			0/0,
			1/1,
			2/0,
			3/-1,
			4/0,
			5/1,
			6/0,
			7/1,
			8/2}
		{
			\fill (\x,\y) circle (2.5pt);
		}
		
	\end{tikzpicture}
	\caption{Lattice-path representation of the word $1\,0\,2\,1\,1\,3\,1\,1$ over $\Sigma=\{0,1,2,3\}$. Up steps correspond to the symbol $1$, while down steps represent the symbols $0$, $2$, and $3$.}
	\label{fig:lattice-path}
	
\end{figure}

Therefore, a word $u\in F$ (and a forbidden pattern in $P$) can be viewed as a lattice path, starting at the origin, consisting of up steps $U$ and $q-1$ distinct coloured down steps $D_j$, and ending weakly above the $x$-axis. 
In Figure~\ref{fig:lattice-path}, the lattice path $UD_0D_2UUD_3UU$ corresponding to the word $1\,0\,2\,1\,1\,3\,1\,1$ over $\Sigma=\{0,1,2,3\}$ is depicted. Note the three different colours for the down steps (dashed, dotted, and normal lines), according to the symbols $0$, $2$, and $3$ of $\Sigma$ corresponding, respectively, to $D_0$, $D_2$, and $D_3$.

If $p_\ell\in P$ is a forbidden pattern, then $i_\ell$ denotes the final height of the corresponding lattice path, that is, the ordinate of its last point. 

A strategy for the enumeration of $F$ can be conducted by using the context-free grammars that are related to the shape of the considered forbidden patterns. For example, considering $P=\{110\}$ an ``ad hoc'' context-free
grammar for the generation of the binary words in $F$ is:

\begin{displaymath}
	\begin{array}{cl}
		\mathcal F & \rightarrow \mathcal{BCA} | \mathcal{BCDA} \\
		\mathcal A & \rightarrow 1 \mathcal A |\varepsilon \\
		\mathcal B & \rightarrow 10\mathcal B | \varepsilon \\
		\mathcal C & \rightarrow 01\mathcal C | \varepsilon \\
		\mathcal D & \rightarrow 00 \mathcal G 11 \\
		\mathcal G & \rightarrow \mathcal B 0 \mathcal G 1 | \mathcal B
	\end{array}
\end{displaymath}

The word $u=001011 \in F$ is
given by the following derivation:

$$\mathcal F \rightarrow \mathcal{BCDA} \rightarrow \mathcal{CDA} \rightarrow \mathcal{DA} \rightarrow
00\mathcal G 11 \mathcal A \rightarrow$$ $$\rightarrow 00\mathcal B11\mathcal A \rightarrow 0010\mathcal B11\mathcal A
\rightarrow 001011\mathcal A \rightarrow 001011.$$

It is not difficult to see that this grammar does not allow the forbidden pattern 110
to be created and, at the same time, it does not allow the
number of $1$'s to be less than the number of $0$'s. By applying the Sch\"{u}tzenberger's methodology \cite{SCH} it is
possible to translate the rules of the grammar into a system
of functional equations whose solution is the generating function $F(x)$
of $F$ according to the number of ones:

\begin{equation*}
	F(x)=\frac{1}{(1-x)^3}(1+\frac{x^2}{1-2x})= \frac{1}{(1-x)(1-2x)}.
\end{equation*}
In this simple case it is possible to derive a closed formula for the number $|F_n|$ of the paths in $F$ having $n$ 1's, that is, $|F_n|=2^{n+1}-1$.

Nevertheless, when the forbidden pattern becomes more complex or the set $P$ contains more than one pattern, the above strategy becomes difficult to apply, and the corresponding generating function becomes considerably more challenging to determine. The aim of this paper is to develop a general approach that does not depend on either the structure of the forbidden patterns or the cardinality of $P$.

\subsection{Method}

We now illustrate the approach. We make the following restrictions in order to  provide a simpler and more detailed illustration of it. Such restrictions do not result in any loss of generality and allow for a straightforward extension to the general case considered in this paper.
We assume:

\begin{itemize}
	\item[-] $\Sigma=\{0,1\}$;
	\item[-] $m=1$;
	\item[-] $i_1=1$.
\end{itemize}
That is, we work with a binary alphabet, a single non-overlapping forbidden pattern ending at height $1$.

Let $p\in\Sigma^*$ be the forbidden pattern. We introduce an augmented 
alphabet $\widehat{\Sigma}$ constituted by the symbols of $\Sigma$ and the special (boxed) character $\raisebox{.05cm}{\boxed{p}}$:
\[
\widehat{\Sigma}=\Sigma\cup\left\{\ \raisebox{.1cm}{\boxed{p}}\ \right\}\ .
\]
As an example, if $p=110$, the augmented alphabet is
\[
\widehat{\Sigma}=\left\{0,1,\raisebox{.0cm}{\boxed{110}}\right\}.
\]
Given a word \(\sigma\in\widehat{\Sigma}^*\), an occurrence of
\(\raisebox{.0cm}{\boxed{110}}\) in \(\sigma\) is simply interpreted as a 
distinguished occurrence of the pattern $p$, and its contribution to 
$|\sigma|$, $|\sigma|_1$, and $|\sigma|_0$ is the same as that of the 
pattern $p$. For example, if
\[
\sigma=100011101\raisebox{.0cm}{\boxed{110}}\,01,
\]
then \(|\sigma|=14\), \(|\sigma|_1=8\), and \(|\sigma|_0=6\). Moreover, the word $\sigma$ has one occurrence of $p$ and one occurrence of $\raisebox{.1cm}{\boxed{p}}$.\\

We define $\widehat{A}$ and $\widehat{B}$ as:
\begin{align*}
	\widehat{A}
	&= \left\{\,u\in\widehat{\Sigma}^*
	\ \middle|\, |u|_1 \ge |u|_0\,\right\},\\[2mm]
	\widehat{B}
	&= \left\{\,u\in\widehat{A}
	\ \middle|\,
	u \text{ contains } p
	\textbf{ or }
	\raisebox{.03cm}{\boxed{p}}\,\right\}.
\end{align*}
To our aim, the set $F$ can be also considered as:
$$F
= \left\{\,u\in\widehat{A}
\ \middle|\,
u \text{ avoids }p\;\textbf{and }
u \text{ avoids }\raisebox{.03cm}{\boxed{p}}\,\right\}.$$

\begin{example} \label{ex1}
If $u \in \widehat{A}$, then either $u \in F$ or $u \in \widehat{B}$. In this second case, for example it is $u=u_1=\alpha p \beta p \gamma  \,{\boxed{p}}\, \delta$ where this factorization shows the unique occurrences of the forbidden patterns. Our strategy is the generation of:
\begin{displaymath}
	\begin{array}{l}
		u_2=\alpha p \beta p \gamma  p \delta \\
		u_3=\alpha p \beta \,{\boxed{p}}\, \gamma  \,{\boxed{p}}\, \delta \\
		u_4=\alpha p \beta \,{\boxed{p}}\, \gamma p \delta \\
		u_5=\alpha\,{\boxed{p}}\ \beta p \gamma \,{\boxed{p}}\, \delta \\
		u_6=\alpha\,{\boxed{p}}\ \beta p \gamma p \delta \\
		u_7=\alpha \,{\boxed{p}}\ \beta \,{\boxed{p}}\, \gamma \,{\boxed{p}}\, \delta \\
		u_8=\alpha \,{\boxed{p}}\ \beta \,{\boxed{p}}\, \gamma p \delta.		
	\end{array}
\end{displaymath}

In other words, for each $u \in \widehat{B}$ we generate all the paths associated to $u$ where the occurrences of the forbidden patterns can be boxed or not. Note that, if $u$ has $h$ occurrences of the forbidden pattern, then $2^h$ paths are generated. 
\end{example}

The set $\widehat{A}$ contains the lattice paths weakly ending above the $x$-axis, the set $\widehat{B}$ collects (bad) paths containing the forbidden pattern, and the following relations hold:

$$
\widehat{B}\subseteq\widehat{A},\ 
F\subseteq\widehat{A},\
\widehat{B}\cap F=\emptyset,\
\widehat{B}\cup F=\widehat{A}.
$$

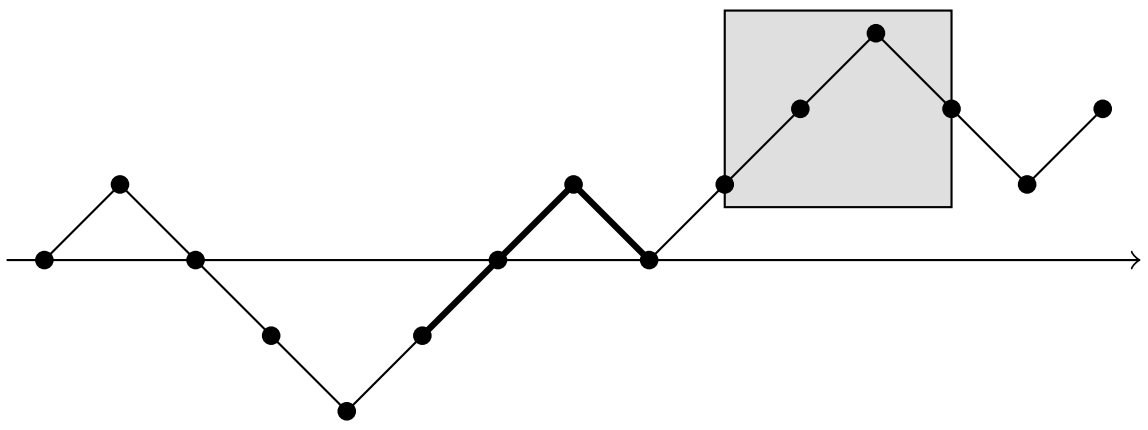
\begin{figure}[ht]
	\centering

\begin{tikzpicture}[scale=.5]

% rettangolo evidenziato (sfondo grigio + contorno)
\filldraw[fill=gray!25,draw=black]
(9,0.7) rectangle (12,3.3);
	
	% asse x
	\draw[->] (-0.5,0)--(14.5,0);
	
	% cammino
	\draw
	(0,0)--(1,1)--(2,0)--(3,-1)--(4,-2)--(5,-1);
	
	% forbidden pattern 110
	\draw[very thick]
	(5,-1)--(6,0)--(7,1)--(8,0);
	
	\draw
	(8,0)--(9,1);
	
	% pattern boxed{110}
	\draw%[very thick]
	(9,1)--(10,2)--(11,3)--(12,2);
	
	% resto del cammino
	\draw
	(12,2)--(13,1)--(14,2);
	
	% vertici
	\foreach \x/\y in {
		0/0,
		1/1,
		2/0,
		3/-1,
		4/-2,
		5/-1,
		6/0,
		7/1,
		8/0,
		9/1,
		10/2,
		11/3,
		12/2,
		13/1,
		14/2}
	{
		\fill (\x,\y) circle (3.5pt);
	}
	
	% etichetta del pattern
	%\node at (10.5,4) {$\boxed{110}$};
	
\end{tikzpicture}
	\caption{Lattice-path representation of the word
	$\sigma=100011101\raisebox{.0cm}{\boxed{110}}\, 01$.}
\label{cammino_sigma}

\end{figure}

In terms of lattice paths, our goal is  the generation and enumeration of the lattice paths consisting of the steps $U$ and $D$, starting from the origin, ending weakly above the $x$-axis,
 %(hereafter simply called lattice paths)
and avoiding the forbidden 
pattern $p$ and the boxed pattern $\raisebox{.03cm}{\boxed{p}}$\,. The representation of $\sigma$ is depicted in Figure \ref{cammino_sigma}. Clearly $\sigma\notin F$, and $\sigma\in \widehat{B}$. 

We shall define two operators, $\Theta$ and $\Psi$, acting on $\widehat{A}$. To this scope we first need to introduce the necessary tools.

\medskip

Let $w\in\widehat{A}$ be a path ending at height $k$ and consider the 
paths $wUD^k$ and $w\,\raisebox{.03cm}{\boxed{p}}\, D^k$. Let $\varphi$ be 
the rightmost prefix of $wUD^k$ and $w\,\raisebox{.03cm}{\boxed{p}}\, D^k$ 
strictly remaining above the $x$-axis, except for the points contained in 
some occurrence of the pattern $\raisebox{.03cm}{\boxed{p}}$\,, 
whose starting point on the $x$-axis is not strictly contained in some 
$\raisebox{.03cm}{\boxed{p}}\,$. Then, the paths $wUD^k$ and $w\,\raisebox{.03cm}{\boxed{p}}\, D^k$\, can be factorized in $v\varphi$.

If $\varphi$ contains some occurrence of $\raisebox{.03cm}{\boxed{p}}\,$, define $z$ be the leftmost point in $\varphi$ with highest ordinate and not strictly contained in some $\raisebox{.03cm}{\boxed{p}}\,$. Clearly, the point $z$ splits $\varphi$ as:
$$
\varphi=\alpha\beta\,, 
$$  
where $\beta$ may be empty and, if $\alpha=\epsilon$, then $\varphi=\epsilon$. Figure \ref{factorsZ_in_wUD^K} shows some illustrative examples.

\begin{figure}[ht]
	\centering
	\begin{subfigure}{0.48\textwidth}
		\centering
		\begin{tikzpicture}[scale=.45]
			
			\draw[->] (-0.5,0)--(16.5,0);

			% CURVA
			\draw
			(0,0)
			.. controls (1,2) and (2,-2) ..
			(2,-1)
			.. controls (4,2) and (5,-2) ..
			(6,0)
			.. controls (6.5,1) and (7,-2.8) ..
			(9,2.5)
			.. controls (9.25,4.25) and (10,-1) ..	
			(11,3);

			% BOX PATTERN
%			\filldraw[fill=gray!25,draw=black]
%			(2.0,-1.4) rectangle (3.2,-.4);
			
			\filldraw[fill=gray!25,draw=black]
			(2.0,-1.5) rectangle (4,.5);

			\foreach \x/\y in {
				11/3,13/4,14/3,15/2,16/1}
			{
				\fill (\x,\y) circle (3.5pt);
			}
			
			\fill (7.75,0) circle (3pt);
			
			\draw
			(11,3)--(13,4)--(14,3)
			--(15,2)--(16,1);		
			
			\filldraw[
			fill=gray!25,
			draw=black
			] 
			(11,2.5) rectangle (13,4.5);
			
			\fill (13,4) circle (5pt);
			\node[right=5pt] at (13,4) {$z$};
			
			\fill (11,3) circle (3pt);
			\fill (13,4) circle (3pt);
			
			\draw[decorate,decoration={brace,amplitude=6pt}]
			(0,4.8) -- (7.70,4.8)
			node[midway,above=5pt] {$v$};
			
			\draw[decorate,decoration={brace,amplitude=6pt}]
			(7.80,4.8) -- (15,4.8)
			node[midway,above=5pt] {$\varphi$};
			
			\draw[dashed]
			(11,3)--(11,0)
			node[midway,right] {$k=3$};
			
			\draw[
			decorate,
			decoration={brace,amplitude=6pt,mirror}
			]
			(7.75,-1) -- (12.95,-1)
			node[midway,below=5pt] {$\alpha$};
			
			\draw[
			decorate,
			decoration={brace,amplitude=6pt,mirror}
			]
			(13.05,-1) -- (16,-1)
			node[midway,below=5pt] {$\beta$};
			
			\draw[
			decorate,
			decoration={brace,amplitude=6pt,mirror}
			]
			(0,-2) -- (11,-2)
			node[midway,below=5pt] {$w$};
			
		\end{tikzpicture}
	\end{subfigure}
	\hfill
	\begin{subfigure}{0.48\textwidth}
		\centering
		\begin{tikzpicture}[scale=.45]
			
			\draw[->] (-0.5,0)--(16.5,0);

			% CURVA
			\draw
%			(0,0)
%			.. controls (1,2) and (2,-2) ..
%			(3,-1)
%			.. controls (4,1) and (5,-2) ..
%			(6,0)
%			.. controls (6.5,1) and (7,-2.8) ..
%			(9,2.5)
%			.. controls (9.25,4.25) and (10,-1) ..	
%			(11,3);
			
			(0,0)
			.. controls (1,2) and (2,-2) ..
			(2,-1)
			.. controls (4,2) and (5,-2) ..
			(6,0)
			.. controls (6.5,1) and (7,-1) ..
			(7.75,0);

			% BOX PATTERN
%			\filldraw[fill=gray!25,draw=black]
%			(2.0,-1.4) rectangle (3.2,-.4);
			
			\filldraw[fill=gray!25,draw=black]
			(2.0,-1.5) rectangle (4,.5);

			\foreach \x/\y in {
				11/3,13/4,14/3,15/2,16/1}
			{
				\fill (\x,\y) circle (3.5pt);
			}
			
			\fill (7.75,0) circle (3pt);
			
			\draw
			(11,3)--(13,4)--(14,3)
			--(15,2)--(16,1);		
			
			\filldraw[
			fill=gray!25,
			draw=black
			] 
			(11,2.5) rectangle (13,4.5);
			
			\fill (9.5, 5.2) circle (5pt);
			\node[right=5pt] at (9.5,5.2) {$z$};
			
			\fill (11,3) circle (3pt);
			\fill (13,4) circle (3pt);
			
			\draw[decorate,decoration={brace,amplitude=6pt}]
			(0,5.8) -- (7.70,5.8)
			node[midway,above=5pt] {$v$};
			
			\draw[decorate,decoration={brace,amplitude=6pt}]
			(7.80,5.8) -- (15,5.8)
			node[midway,above=5pt] {$\varphi$};
			
			\draw[dashed]
			(11,3)--(11,0)
			node[midway,right] {$k=3$};
			
			\draw[
			decorate,
			decoration={brace,amplitude=6pt,mirror}
			]
			(7.75,-1) -- (9.45,-1)
			node[midway,below=5pt] {$\alpha$};
			
			\draw[
			decorate,
			decoration={brace,amplitude=6pt,mirror}
			]
			(9.55,-1) -- (16,-1)
			node[midway,below=5pt] {$\beta$};
			
			\draw[
			decorate,
			decoration={brace,amplitude=6pt,mirror}
			]
			(0,-2) -- (11,-2)
			node[midway,below=5pt] {$w$};
			
			\draw
			(7.75,0)
			.. controls (8.2,0.8) and (8.6,3.2) ..
			(9.1,4.8)
			.. controls (9.5,5.5) and (9.9,5.2) ..
			(10.3,4.2)
			.. controls (10.7,3.2) and (10.9,2.8) ..
			(11,3);
			
		\end{tikzpicture}
	\end{subfigure}
		
	\caption{\mbox{Examples of factors $\varphi, v,\alpha, \beta$} and point $z$ in a path $w\,\raisebox{.03cm}{\boxed{p}}\,D^k$.}
	
	\label{factorsZ_in_wUD^K}
\end{figure}

\noindent Finally, defining $\varphi^c$ as the suffix obtained by switching $U$ and $D$, now we can define $\Theta$ and $\Psi$.

\begin{equation}\label{operators}
\begin{aligned}
	\Theta(w)
	&=\Bigg\{wU,wUD,wUD^2,\ldots,wUD^k,wUD^{k+1},
	\bigg\{
	\begin{array}{ll}
		v\varphi^cU & \text{if } \raisebox{.03cm}{\boxed{p}}\notin \varphi,\\[3pt]
		vD\beta\alpha & \text{if } \raisebox{.03cm}{\boxed{p}}\in \varphi
	\end{array}
	\bigg\}
	\Bigg\},\\[8pt]
	\Psi(w)
	&=\Bigg\{w\raisebox{.03cm}{\boxed{p}},w\raisebox{.03cm}{\boxed{p}}D,w\raisebox{.03cm}{\boxed{p}}D^2,
	\ldots,w\raisebox{.03cm}{\boxed{p}}D^k,w\raisebox{.03cm}{\boxed{p}}D^{k+1},vD\beta\alpha
	\Bigg\}.
\end{aligned}
\end{equation}

Recalling that:
\begin{itemize}
	\item we are enumerating according to the number of $1$'s;
	\item $m=1$, i.e., we are dealing with only one forbidden pattern;
	\item the number of $1$'s in the forbidden pattern is $j_1$;
\end{itemize}
we have the following maps:
\[
\Theta:\widehat{A}_t\longrightarrow\widehat{A}_{t+1}
\qquad\text{and}\qquad
\Psi:\widehat{A}_t\longrightarrow\widehat{B}_{t+j_1},
\]
where $\widehat{A}_t=\left\{w\in \widehat{A}\ \middle|\, |w|_1=t \right\}$. Then, 
$$
\widehat{A}_{t}=
\begin{cases}
	\ \emptyset, & \text{if } t=0\ ,\\
	&\\
	\ \Theta(\widehat{A}_{t-1}) \cup \Psi(\widehat{A}_{t-j_1}), & \text{if } t>0\ .
\end{cases}
$$
Similarly, the paths in \(\widehat{B}_t\) are obtained by applying the operators \(\Theta\) and \(\Psi\) to paths in \(\widehat{A}\). However, unlike the case of \(\widehat{A}_t\), we can not provide a general recursive definition of \(\widehat{B}_t\) directly in terms of these two operators, since its structure depends on the specific forbidden pattern.

Nevertheless, we can partition \(\widehat{B}_t\) into two subsets, according to whether the last occurrence of the forbidden pattern is boxed or not. More precisely, we have $\widehat{B}_{t}=\overset{\Box}{B}_t \cup B_t$.

It is easily to verify that 
$$
\overset{\Box}{B}_{t}=
\begin{cases}
	\ \emptyset, & \text{if } t < j_1\ ,\\
	&\\
	\ \Theta(\overset{\Box}{B}_{t-1}) \cup \Psi(\widehat{A}_{t-j_1}), & \text{if } t \geq j_1\ .
\end{cases}
$$

Moreover, it is proved that $|\overset{\Box}{B}_{t}|=|B_t|$ (see \cite{BGPP}). Referring to Example \ref{ex1}, we have that $\{u_1,u_3,u_5,u_7\} \subseteq \overset{\Box}{B}_t$ and $\{u_2,u_4,u_6,u_8\} \subseteq B_t$. In general, having $h$ occurrences of the forbidden patterns, then $2^{h-1}$ belongs to $\overset{\Box}{B}_t$ and $2^{h-1}$ to $B_t$. In order to point out the relation  between a path in $\overset{\Box}{B}_t$ and its corresponding in $B_t$ (referring to Example \ref{ex1}, the path $u_i$ corresponds to $u_{i+1}$, for $i=1,3,5,7$), we now introduce a labeling scheme, which also describes the action of \(\Theta\) and \(\Psi\) independently of the specific structure of the forbidden pattern.

\subsection{Generating approach}

Assigning to each path of $\widehat{A}$ a label $(k)$ corresponding to its final height, the action of $\Theta$ on a general path $w\in \widehat{A}$ generates a set of paths having final height equal to $k+1,k,k-1, \ldots, 0,0$. Therefore, the generation of the action of $\Theta$ can be encoded by the following production in the context of succession rules:

\begin{equation*}
	(k) \stackrel{1}{\rightsquigarrow}\  (k+1)(k)(k-1)\ldots(2)(1)(0)_2(0)_1
\end{equation*}
where a path labelled $(k)$ (on the left-hand side) generates exactly $k+3$ paths labelled $(k+1), (k), (k-1), \ldots, (2), (1),(0)_2, (0)_1$ (the labels on the right-hand side of $\stackrel{1}{\rightsquigarrow}$).
The $1$ over the $\stackrel{\phantom{1}}{\rightsquigarrow}$ indicates that each generated path has one more $1$ than its parent path. Finally, labels $(0)_2$ and $(0)_1$ distinguish the two different paths of final height $0$ generated from $w$ in two different ways, which are $wUD^{k+1}$ and either $v\phi^cU$ or $vD\beta\alpha$ (see (\ref{operators})). 

\bigskip

Assigning to each path of $\widehat{A}$ a label $(k)$ corresponding to its final height, the action of $\Psi$ on a general path $w\in \widehat{A}$ generates a set of paths having final height equal to $k+1,k,k-1, \ldots, 0,0$. Therefore, the action of $\Psi$ can be encoded by the following production:

\begin{equation*}
	%\label{catalan}
	(k) \stackrel{j_1}{\rightsquigarrow} (\overline{k+1})(\overline{k})(\overline{k-1})\cdots
	(\overline{2})(\overline{1})(\overline{0})_2(\overline{0})_1 .
\end{equation*}

In this case, the superscript \(j_1\) indicates that each generated path contains \(j_1\) more occurrences of \(1\) than its parent path. The overline distinguishes those paths generated through the insertion of the boxed forbidden pattern. The labels $(\overline{0})_2$ and $(\overline{0})_1$ distinguish the two different paths of final height $0$ generated from $w$ in two different ways, which are $w \,\raisebox{.03cm}{\boxed{p}}D^{k+1}$ and $vD\beta\alpha$ (see (\ref{operators})). 

The above actions can be formally described by means of the following jumping and marked succession rule (see \cite{W95,W96,BGPP} for a detailed description of the concept of succession rule) where the first production (called the \emph{axiom}) corresponds to the empty path $\epsilon$, which is the unique path that is not generated from  any other path.

\begin{equation}\label{basic}
	%\label{catalan}
	\left\{
	\begin{array}{ll}
		(0) & \\
		(k) & \stackrel{1}{\rightsquigarrow}\  (k+1)(k)(k-1)\ldots(2)(1)(0)_2(0)_1 \\
		(k) & \stackrel{j_1}{\rightsquigarrow} (\overline{k+1})(\overline{k})(\overline{k-1})\cdots
		(\overline{2})(\overline{1})(\overline{0})_2(\overline{0})_1.
	\end{array}
	\right.
\end{equation}

In general, paths can therefore carry two types of labels: ordinary labels \((k)\) and marked labels \((\overline{k})\). The above presented construction is then summarized in the succession rule (\ref{basic}). Note that the label $(k)$, on the left-hand side of it, could be marked. In this case we assume that the operation \(\Theta\) preserves the type of the label, whereas \(\Psi\) switches it. Such an assumption is strictly related to enumerative reasons that we are going to present in the following.  

The two types of labels allow us to distinguish paths according to whether they belong to the ordinary or to the marked class. In particular, two paths in \(\widehat{B}_t\) that differ only in the boxing of their last occurrence of the forbidden pattern are associated with labels of the same numerical value but of different types. More precisely, one path receives an ordinary label, whereas the other receives the corresponding marked label.

Since \(|\overset{\Box}{B}_t|=|B_t|\), the marked labels can be paired with ordinary labels having the same numerical value. Moreover, $F_t=\widehat{A}_t \setminus \widehat{B}_t = \widehat{A}_t \setminus (\overset{\Box}{B}_{t} \cup B_t)$. Then

\[
|F_t|=|\widehat{A}_t| - 2|\overset{\Box}{B}_{t}|=|\widehat{A}_t| - |\widehat{B}_{t}|.
\]

In particular, each path in $\widehat{A}$, with a given label, and having the last occurrence of the forbidden pattern boxed or not boxed  numerically deletes the corresponding twin path with the switched label. Referring to Example \ref{ex1} the path $u_i$ deletes $u_{i+1}$, for $i=1,3,5,7$. Note that, this cancellation accounts for the paths belonging to $\overset{\Box}{B}_t$ or $B_t$ and retains the paths belonging to $\widehat{A}_t$ avoiding the forbidden pattern, that is, the paths of $F_t$.

More precisely, let $N$ be the set of paths generated by the $\Theta$ and $\Psi$ coded by ordinary (non-marked) labels and $M$
be the set coded by marked ones. Denoting $M_{{\widehat{A}_t}}$ the marked labels in $\widehat{A}_t$, we have $M_{\widehat{A}_t}=M_{\widehat{B}_{t}}$ since the paths having marked labels surely belongs to $\widehat{B}_{t}$. Clearly, $N=N_{{\widehat{A}_t}}$. We have $|F_t|=|\widehat{A}_t| - |\widehat{B}_{t}|=|N_{\widehat{A}_t}|+|M_{\widehat{A}_t}|-(|N_{\widehat{B}_{t}}|+|M_{\widehat{B}_{t}}|)$. Since $|N_{\widehat{B}_{t}}|=|M_{\widehat{B}_{t}}|$ (from the construction that leads to $|\overset{\Box}{B}_t|=|B_t|$), then $|F_t|=|N_{\widehat{A}_t}|-|M_{\widehat{B}_t}|= |N| - |M|$. Referring to Example \ref{ex1}, we have $\{u_2,u_3,u_5,u_8\} \subseteq N_{\widehat{B}_t}$ and $\{u_1,u_4,u_6,u_7\} \subseteq M_{\widehat{B}_t}$.

Finally, we recall that this construction relies on the assumption that the forbidden pattern is non-overlapping. This condition ensures that each occurrence of the forbidden pattern can be uniquely identified when applying the insertion operation \(\Psi\). Without this assumption, different overlapping occurrences could lead to ambiguities in the boxing procedure, and the above correspondence would no longer be guaranteed. For instance, consider the word \(\sigma=1110110101\) and the forbidden pattern \(p=1101\), which is overlapping. In this case, the word \(\sigma\) contains two occurrences of \(p\). When operator $\Psi$ and $\Theta$ are applied for the generation of $\widehat{A}_7$, we obtain, among the other paths, the following ones:
\[
\sigma_1=1\,\boxed{1101}\,10101
\]
and
\[
\sigma_2=1110\,\boxed{1101}\,01.
\]

The label of $\sigma$ is $(4)$, while the $\sigma_2$ is $(\overline 4)$. According to our argument, these two labels delete each other. Nevertheless, the ones associated to $\sigma_1$ has not the killer twin, since it has not been generated.   
%(2) -> mark(3) -> mark(4), (1)-> marc(3) -> marc(3) -> marc(3) -> marc(4)
Such situations, in which multiple overlapping occurrences of the same forbidden pattern may arise, are not addressed in this work.
\section{Enumeration}
In this Section, we apply the previous argument in order to enumerate $F$, according to the number of $1$. First, we generalize to a $q$-ary alphabet the enumeration provided in \cite{BGPP}, then we consider also general forbidden patterns $p_\ell$ with $i_\ell=|p_\ell|_1-\sum_{a\in\Sigma\setminus\{1\}}|p_\ell|_a
\geq 1 $.
\subsection{The case $q \geq 2$ and $i_\ell=1$}
Generalizing to the case $q \geq 2$ and  $P=\{p_1,p_2,\ldots,p_m\}$, such that
$|p_\ell|_1=j_\ell$ and $|p_\ell|_1-\sum_{a\in\Sigma\setminus\{1\}}|p_\ell|_a
=i_\ell = 1$, with $\ell=1, \ldots, m$, the succession rule (\ref{basic}) becomes:
\begin{equation}
	\label{RuleQariaj1jm} \left\{
	\begin{array}{cl}
		(0) & \\
		(k) & \stackrel{1}{\rightsquigarrow} (k+1)(k)^{(q-1)}(k-1)^{(q-1)^2}(k-2)^{(q-1)^3}\cdots(1)^{(q-1)^k}(0)_2^{(q-1)^{k+1}}(0)_1^{(q-1)^{k+1}}   \\
		(k) & \stackrel{j_1}{\rightsquigarrow} (\overline{k+1})(\overline{k})^{(q-1)}(\overline{k-1})^{(q-1)^2}(\overline{k-2})^{(q-1)^3}\cdots(\overline{1})^{(q-1)^k}(\overline{0})_2^{(q-1)^{k+1}}(\overline{0})_1^{(q-1)^{k+1}}\\
		(k) & \stackrel{j_2}{\rightsquigarrow} (\overline{k+1})(\overline{k})^{(q-1)}(\overline{k-1})^{(q-1)^2}(\overline{k-2})^{(q-1)^3}\cdots(\overline{1})^{(q-1)^k}(\overline{0})_2^{(q-1)^{k+1}}(\overline{0})_1^{(q-1)^{k+1}}\\
		\vdots\\
		(k) & \stackrel{j_m}{\rightsquigarrow} (\overline{k+1})(\overline{k})^{(q-1)}(\overline{k-1})^{(q-1)^2}(\overline{k-2})^{(q-1)^3}\cdots(\overline{1})^{(q-1)^k}(\overline{0})_2^{(q-1)^{k+1}}(\overline{0})_1^{(q-1)^{k+1}}.
		\\
	\end{array}
	\right.
\end{equation}

Clearly, the exponents of the labels keep tracks of the $q-1$ colours of $D$ steps.

In order to obtain the enumeration of the class
$F_t$ according to the number of $U$ steps, we use
a standard method for the enumeration of
combinatorial objects which admit recursive descriptions in terms
of generating trees.

The paths in $N$ with $n$ rise steps are obtained from the paths
in $N$ with $n-1$ rise steps by means of the first production of
(\ref{RuleQariaj1jm}) and from those in $M$ with $n-j_\ell$
rise steps, where $\ell=1, \ldots, m$, by means of the other productions of (\ref{RuleQariaj1jm}).

The paths in $M$ with $n$ rise steps are obtained from the paths
in $M$ with $n-1$ rise steps by means of the first production of
(\ref{RuleQariaj1jm}) and from those in $N$ with $n-j_\ell$
rise steps, where $\ell=1, \ldots, m$, by means of the other productions of (\ref{RuleQariaj1jm}).

Let $N(x,y)=\displaystyle \sum_{\omega \in N} x^{n(\omega)} y^{h(\omega)}$ be the bivariate generating function, where $n(\omega)$ denotes the number of 1's in $\omega$ and $h(\omega)$ is the final height of $\omega$. 

Analogously, we define $M(x,y)=\displaystyle \sum_{\omega \in M} x^{n(\omega)} y^{h(\omega)}$.
 
The generating function we are interested in is clearly $F(x,y)=N(x,y)-M(x,y)$.
Since our goal is the enumeration of the paths in $F$ according the number of ones, we are looking for $F(x,1)$.

From (\ref{RuleQariaj1jm}) we deduce that:
\begin{eqnarray*}
	N(x,y)&=& 1+\sum_{\omega\in
		N}\left(\sum_{s=0}^{h(\omega)+1} \left((q-1)^{h(\omega)+1-s}x^{n(\omega)+1}y^s\right)+(q-1)^{h(\omega)+1}x^{n(\omega)+1}y^0\right)+\\
	&&+\sum_{\omega\in
		M}\left(\sum_{s=0}^{h(\omega)+1} \left((q-1)^{h(\omega)+1-s}x^{n(\omega)+j_1}y^s\right)+(q-1)^{h(\omega)+1}x^{n(\omega)+j_1}y^0\right)+\\
	&&\vdots\\
	&&+\sum_{\omega\in
		M}\left(\sum_{s=0}^{h(\omega)+1} \left((q-1)^{h(\omega)+1-s}x^{n(\omega)+j_m}y^s\right)+(q-1)^{h(\omega)+1}x^{n(\omega)+j_m}y^0\right)
\end{eqnarray*}
and
\begin{eqnarray*}
M(x,y)&=& \sum_{\omega\in
	M}\left(\sum_{s=0}^{h(\omega)+1} \left((q-1)^{h(\omega)+1-s}x^{n(\omega)+1}y^s\right)+(q-1)^{h(\omega)+1}x^{n(\omega)+1}y^0\right)+\\
&&+\sum_{\omega\in
	N}\left(\sum_{s=0}^{h(\omega)+1} \left((q-1)^{h(\omega)+1-s}x^{n(\omega)+j_1}y^s\right)+(q-1)^{h(\omega)+1}x^{n(\omega)+j_1}y^0\right)+\\
&&\vdots\\
&&+\sum_{\omega\in
	N}\left(\sum_{s=0}^{h(\omega)+1} \left((q-1)^{h(\omega)+1-s}x^{n(\omega)+j_m}y^s\right)+(q-1)^{h(\omega)+1}x^{n(\omega)+j_m}y^0\right)
\end{eqnarray*}
  
Reducing we obtain:
\begin{eqnarray*}
	N(x,y)&=& 1+\sum_{\omega\in
		N}\left((q-1)^{h(\omega)+1}x^{n(\omega)+1} \sum_{s=0}^{h(\omega)+1}\left(\frac{y}{q-1}\right)^s+(q-1)x(q-1)^{h(\omega)}x^{n(\omega)}\right)+\\
	&&+\sum_{\omega\in
		M}\left((q-1)^{h(\omega)+1}x^{n(\omega)+j_1} \sum_{s=0}^{h(\omega)+1}\left(\frac{y}{q-1}\right)^s+(q-1)x^{j_1}(q-1)^{h(\omega)}x^{n(\omega)}\right)+\\
	&&\vdots\\
	&&+\sum_{\omega\in
		M}\left((q-1)^{h(\omega)+1}x^{n(\omega)+j_m} \sum_{s=0}^{h(\omega)+1}\left(\frac{y}{q-1}\right)^s+(q-1)x^{j_m}(q-1)^{h(\omega)}x^{n(\omega)}\right)\\
		&=& 1+(q-1)x \sum_{\omega\in N} (q-1)^{h(\omega)} x^{n(\omega)} \frac{y^{h(\omega)+2}-(q-1)^{h(\omega)+2}}{(q-1)^{h(\omega)+1}(y-(q-1))}+(q-1)x N(x,q-1)+\\
		&&+(q-1)\sum_{\ell=1}^{m}x^{j_\ell} \left(\sum_{\omega\in M} (q-1)^{h(\omega)} x^{n(\omega)} 
		\frac{y^{h(\omega)+2}-(q-1)^{h(\omega)+2}}{(q-1)^{h(\omega)+1}(y-(q-1))}+(q-1) M(x,q-1)\right)\\
		&=& 1 + \frac{xy^2}{y-(q-1)} N(x,y) - \frac{x(q-1)^2}{y-(q-1)} N(x,q-1)+(q-1)xN(x,q-1)+\\
		&&+ \sum_{\ell=1}^{m}x^{j_\ell}\left(\frac{y^2}{y-(q-1)} M(x,y) - \frac{(q-1)^2}{y-(q-1)} M(x,q-1)+(q-1)M(x,q-1) \right) \ ,
\end{eqnarray*}

and similarly:
\begin{eqnarray*}
	M(x,y)&=& \frac{xy^2}{y-(q-1)} M(x,y) - \frac{x(q-1)^2}{y-(q-1)} M(x,q-1)+(q-1)xM(x,q-1)+\\
&&+ \sum_{\ell=1}^{m}x^{j_\ell}\left(\frac{y^2}{y-(q-1)} N(x,y) - \frac{(q-1)^2}{y-(q-1)} N(x,q-1)+(q-1)N(x,q-1) \right) \ .
\end{eqnarray*}

Then:
\begin{eqnarray*}
	F(x,y)&=& N(x,y)-M(x,y)\\
	&=&1+\frac{xy^2}{y-(q-1)} F(x,y) - \frac{x(q-1)^2}{y-(q-1)} F(x,q-1)+(q-1)xF(x,q-1)-\\
	&&- \sum_{\ell=1}^{m}x^{j_\ell}\frac{y^2}{y-(q-1)} F(x,y) + \sum_{\ell=1}^{m}x^{j_\ell}\frac{(q-1)^2}{y-(q-1)} F(x,q-1)-(q-1)\sum_{\ell=1}^{m}x^{j_\ell}F(x,q-1) \ ,
\end{eqnarray*}
which boils down to
\begin{eqnarray*}
	&&F(x,y)\left(y^2\left(\sum_{\ell=1}^{m}x^{j_\ell}-x\right)+y-(q-1)\right) =\\ &&=y-(q-1)+(q-1)F(x,q-1)\left(2(q-1)\sum_{\ell=1}^{m}x^{j_\ell} - y\sum_{\ell=1}^{m}x^{j_\ell} -2x(q-1)+xy\right) \ .
\end{eqnarray*}

Using the Kernel method \cite{Kernel}, we set
$y^2\left(\sum_{\ell=1}^{m}x^{j_\ell}-x\right)+y-(q-1)=0$. This allows us to isolate $F(x,q-1)$, obtaining the following explicit expression:

$$
F(x,q-1)=\frac{q-1-y_0(x)}{(q-1)\left(\sum_{\ell=1}^{m}x^{j_\ell}-x\right)\left(2(q-1)-y_0(x)\right)}
$$
where
$$
y_0(x)= \frac{-1 + \sqrt{1+4(q-1)\left(\sum_{\ell=1}^{m}x^{j_\ell}-x\right)}}{2\left(\sum_{\ell=1}^{m}x^{j_\ell}-x\right)} .
$$

Setting $y=1$ in $F(x,y)$, we obtain
\begin{eqnarray*}
	&&F(x,1)\left(\sum_{\ell=1}^{m}x^{j_\ell}-x-(q-2)\right) =\\ &&=2-q+(q-1)F(x,q-1)\left(2(q-1)\sum_{\ell=1}^{m}x^{j_\ell} - \sum_{\ell=1}^{m}x^{j_\ell} -2x(q-1)+x\right),
\end{eqnarray*}

and substituting the previous expression for $F(x,q-1)$, we finally obtain

\begin{equation}\label{fgen}
F(x,1)=\frac{(q-1)(y_0(x)-1)}{(2(q-1)-y_0(x))((q-2)+x-\sum_{\ell=1}^{m}x^{j_\ell})}.
\end{equation}

For $q=2$, the above expression reduces to the formula in \cite{BGPP}, thus verifying that the above result provides a generalization to arbitrary $q$ of the corresponding case.

As an example, the generating function according to the number of $1$'s of the paths in $\Sigma=\{0,1,2\}$ (with $q=3$) avoiding every couple of non-overlapping forbidden patterns having 3 up steps, that is $j_1=j_2=3$ (e.g., $P=\{11102,11012\}$ or $P=\{11122,11012\}$),  is given by

$$
F(x)=\frac{2(y_0(x)-1)}{(4-y_0(x))(1+x-x^3)}
$$   
where
$$
y_0(x)=\frac{-1+\sqrt{1-8x+16x^2}}{2x(2x^2-1)} .
$$

The first terms of the enumerating sequence are $1,5,31,199,1347,9371,66435,447123, \ldots$, which is not recorded in \cite{OEIS}.

\subsection{The case $q \geq 2$ and $i_\ell \geq 1$}
Generalizing to the case $q \geq 2$ and  $P=\{p_1,p_2,\ldots,p_m\}$, such that
$|p_\ell|_1=j_\ell$ and $|p_\ell|_1-\sum_{a\in\Sigma\setminus\{1\}}|p_\ell|_a
=i_\ell \geq 1$, with $\ell=1, \ldots, m$, the succession rule (\ref{RuleQariaj1jm}) becomes:
{\small
\begin{equation}
	\label{Ruleqi} \left\{
	\begin{array}{ccl}
		(0) && \\
		&&\\
		(k) & \stackrel{1}{\rightsquigarrow}& (k+1)(k)^{(q-1)}(k-1)^{(q-1)^2}(k-2)^{(q-1)^3}\cdots(1)^{(q-1)^k}(0)_2^{(q-1)^{k+1}}(0)_1^{(q-1)^{k+1}}   \\
		&&\\
		(k) & \stackrel{j_1}{\rightsquigarrow} & (\overline{k+i_1})(\overline{k+i_1-1})^{(q-1)}(\overline{k+i_1-2})^{(q-1)^2}\cdots(\overline{i_1-1})_2^{(q-1)^{k+1}}\cdots(\overline{1})_2^{(q-1)^{k+i_1-1}}(\overline{0})_2^{(q-1)^{k+i_1}}\\
		&& (\overline{i_1-1})_1^{(q-1)^{k+1}} \cdots  ((\overline{1})_1^{i_1-1})^{(q-1)^{k+i_1-1}} ((\overline{0})_1^{i_1})^{(q-1)^{k+i_1}}\\
		&&\\
			(k) & \stackrel{j_2}{\rightsquigarrow} & (\overline{k+i_2})(\overline{k+i_2-1})^{(q-1)}(\overline{k+i_2-2})^{(q-1)^2}\cdots(\overline{i_2-1})_2^{(q-1)^{k+1}}\cdots(\overline{1})_2^{(q-1)^{k+i_2-1}}(\overline{0})_2^{(q-1)^{k+i_2}}\\
		&& (\overline{i_2-1})_1^{(q-1)^{k+1}} \cdots  ((\overline{1})_1^{i_2-1})^{(q-1)^{k+i_2-1}} ((\overline{0})_1^{i_2})^{(q-1)^{k+i_2}}\\
		\vdots&& \\
		&&\\
		(k) & \stackrel{j_m}{\rightsquigarrow} & (\overline{k+i_m})(\overline{k+i_m-1})^{(q-1)}(\overline{k+i_m-2})^{(q-1)^2}\cdots(\overline{i_m-1})_2^{(q-1)^{k+1}}\cdots(\overline{1})_2^{(q-1)^{k+i_m-1}}(\overline{0})_2^{(q-1)^{k+i_m}}\\
		&& (\overline{i_m-1})_1^{(q-1)^{k+1}} \cdots  ((\overline{1})_1^{i_m-1})^{(q-1)^{k+i_m-1}} ((\overline{0})_1^{i_m})^{(q-1)^{k+i_m}}
	\end{array}
	\right.
\end{equation}
}
Note that, since the forbidden pattern has final height equal to $i_\ell \geq 1$, for a given $\ell=1,\ldots,m$, it is clear that the paths labelled by $(\overline{0})_2^{(q-1)^{k+1}}$ in the succession rule (\ref{RuleQariaj1jm}), with $i_\ell =1$ and final height equal to $0$, now are encoded by the label $(\overline{i_\ell-1})_2^{(q-1)^{k+1}}$ having final height $i_\ell-1$. Then, the production of the label $(k)$ must be completed with the paths $w\,\raisebox{.03cm}{\boxed{p}}\,D^{k+2}, \cdots, w\,\raisebox{.03cm}{\boxed{p}}\,D^{k+i_\ell-1},w\,\raisebox{.03cm}{\boxed{p}}\,D^{k+i_\ell}$. This gives the labels $(\overline{i_\ell-2})_2^{(q-1)^{k+2}}\cdots (\overline{1})_2^{(q-1)^{k+i_\ell-1}} (\overline{0})_2^{(q-1)^{k+i_\ell}}$ in the succession rule (\ref{Ruleqi}), extending the definition of the operator $\Psi$. A similar argument can be conducted for the paths having labels $(\overline{0})_1^{(q-1)^{k+1}}$ in the succession rule (\ref{RuleQariaj1jm}): they become  $(\overline{i_\ell-1})_1^{(q-1)^{k+1}} \cdots  ((\overline{1})_1^{i_\ell-1})^{(q-1)^{k+i_\ell-1}} ((\overline{0})_1^{i_\ell})^{(q-1)^{k+i_\ell}}$ in the succession rule (\ref{Ruleqi}).

We deduce that:
\begin{eqnarray*}
	N(x,y)&=& 1+\sum_{\omega\in
		N}\left(\sum_{s=0}^{h(\omega)+1} \left((q-1)^{h(\omega)+1-s}x^{n(\omega)+1}y^s\right)+(q-1)^{h(\omega)+1}x^{n(\omega)+1}y^0\right)+\\
	&&+\sum_{\ell=1}^m\sum_{\omega\in
		M}\left(\sum_{s_\ell=0}^{h(\omega)+i_\ell} \left((q-1)^{h(\omega)+i_\ell-s_\ell}x^{n(\omega)+j_\ell}y^{s_\ell}\right)
		+ \sum_{t_\ell=1}^{i_\ell} (q-1)^{h(\omega)+t_\ell} t_\ell x^{n(\omega)+j_\ell} y^{i_\ell-t_\ell}
		\right)\\
			&=& 1 + \frac{xy^2}{y-(q-1)} N(x,y) - \frac{x(q-1)^2}{y-(q-1)} N(x,q-1)+(q-1)xN(x,q-1)+\\
		&&+ \sum_{\ell=1}^{m}x^{j_\ell}\left(\frac{y^{i_\ell+1}}{y-(q-1)} M(x,y) - \frac{(q-1)^{i_\ell+1}}{y-(q-1)} M(x,q-1)\right)+\\
		&&+\sum_{\ell=1}^{m}x^{j_\ell}\left((q-1)^{i_\ell} \left( \frac{i_\ell-(i_\ell+1)(\frac{y}{q-1})+(\frac{y}{q-1})^{i_\ell+1}}{(1-(\frac{y}{q-1}))^2} \right)  M(x,q-1) \right) \ ,
\end{eqnarray*}
and 
\begin{eqnarray*}
	M(x,y)&=& \sum_{\omega\in
		M}\left(\sum_{s=0}^{h(\omega)+1} \left((q-1)^{h(\omega)+1-s}x^{n(\omega)+1}y^s\right)+(q-1)^{h(\omega)+1}x^{n(\omega)+1}y^0\right)+\\
	&&+\sum_{\ell=1}^m\sum_{\omega\in
		N}\left(\sum_{s_\ell=0}^{h(\omega)+i_\ell} \left((q-1)^{h(\omega)+i_\ell-s_\ell}x^{n(\omega)+j_\ell}y^{s_\ell}\right)
	+ \sum_{t_\ell=1}^{i_\ell} (q-1)^{h(\omega)+t_\ell} t_\ell x^{n(\omega)+j_\ell} y^{i_\ell-t_\ell}
	\right)\\
	&=& \frac{xy^2}{y-(q-1)} M(x,y) - \frac{x(q-1)^2}{y-(q-1)} M(x,q-1)+(q-1)xM(x,q-1)+\\
	&&+ \sum_{\ell=1}^{m}x^{j_\ell}\left(\frac{y^{i_\ell+1
	}}{y-(q-1)} N(x,y) - \frac{(q-1)^{i_\ell+1}}{y-(q-1)} N(x,q-1)\right)+\\
	&&+\sum_{\ell=1}^{m}x^{j_\ell}\left((q-1)^{i_\ell} \left( \frac{i_\ell-(i_\ell+1)(\frac{y}{q-1})+(\frac{y}{q-1})^{i_\ell+1}}{(1-(\frac{y}{q-1}))^2} \right)  N(x,q-1) \right).
\end{eqnarray*}

Then, considering $F(x,y)=N(x,y)-M(x,y)$, we have:
\begin{eqnarray*}
	&&F(x,y)\left(y^2\left(\sum_{\ell=1}^{m}x^{j_\ell}y^{i_\ell-1}-x\right)+y-(q-1)\right)\\
	&&=y-(q-1)+(q-1)F(x,q-1)\Bigg(
	x(y-2(q-1)) +\sum_{\ell=1}^{m}x^{j_\ell}(q-1)^{i_\ell-1}
	\left(q-1+(q-1-y)\Phi_{i_\ell}(y)\right)
	\Bigg),
\end{eqnarray*}
where 
$$\Phi_{i_\ell}(y)=\left(\frac{i_\ell-(i_\ell+1)(\frac{y}{q-1})+(\frac{y}{q-1})^{i_\ell+1}}{(1-(\frac{y}{q-1}))^2}\right)$$
reducing to $1$ when $i_\ell=1$.
	
We consider the functional equation previously obtained for the generating function \(F(x,y)\). For the sake of simplicity, we assume that
$m=1$, $j=j_\ell>2$, $i=i_\ell$, and $r=q-1$, then we introduce 
$$K(x,y)=x^j y^{i+1}-xy^2+y-r$$
and
$$C(x,y)=
r^ix^j+r^{i-1}x^j(r-y)\Phi_i(y)
+x(y-2r).
$$

The functional equation can be rewritten as
\begin{equation}
	\label{total}
	F(x,y)K(x,y)
	=
	y-r+rF(x,r)C(x,y).
\end{equation}

We first consider the kernel equation $K(x,Y(x))=0$. Let
$Y(x)=\sum_{n\geq 0}a_nx^n$ be its formal power series solution. The kernel equation is equivalent to
\begin{equation}
	\label{kernel}
	Y(x)=r+xY(x)^2-x^jY(x)^{i+1},
\end{equation}
with initial condition $a_0=r=q-1$.

By comparing the coefficients of $x^n$ in (\ref{kernel}), we obtain the recurrence
\begin{equation}
	\label{series}
	a_n=
	\sum_{k=0}^{n-1}a_ka_{n-1-k}
	-
	\mathbf{1}_{\{n\geq j\}}
	\sum_{\substack{
			k_1+\cdots+k_{i+1}=n-j\\
			k_1,\ldots,k_{i+1}\geq0
	}}
	a_{k_1}\cdots a_{k_{i+1}},
	\qquad n\geq1.
\end{equation}
Here, $\mathbf{1}_{\{n\geq j\}}$ denotes the indicator function, which equals $1$ if $n\geq j$ and $0$ otherwise.

%We deduce that, for \(0\leq n< j\), the coefficients in (\ref{series}) satisfy
%\[
%a_n=C_n r^{n+1},
%\]
%where
%\[
%C_n=\frac{1}{n+1}\binom{2n}{n}
%\]
%is the \(n\)-th Catalan number.

We now apply the kernel method to (\ref{total}). By substituting \(y=Y(x)\), and using \(K(x,Y(x))=0\), we obtain
\[
0=Y(x)-r+rF(x,r)C(x,Y(x)).
\]
Therefore,
\begin{equation}
	\label{Effe1}
	F(x,r)=
	\frac{r-Y(x)}{rC(x,Y(x))}.
\end{equation}

Substituting (\ref{Effe1}) back into (\ref{total}), we obtain the general expression
\begin{equation}
	\label{Effe2}
	F(x,y)=
	\frac{
		y-r+
		\displaystyle\frac{(r-Y(x))C(x,y)}
		{C(x,Y(x))}
	}{
		x^jy^{i+1}-xy^2+y-r
	}.
\end{equation}

Thus, the generating function \(F(x,y)\) is expressed in terms of the formal power series \(Y(x)\), whose coefficients are recursively determined by (\ref{series}).

Finally, we are interested in the generating function \(F(x,1)\), which is obtained by setting \(y=1\) in (\ref{Effe2}). Therefore, we obtain
\begin{equation}
	\label{Fx1}
	F(x,1)=
	\frac{
		1-r+
		\displaystyle\frac{(r-Y(x))C(x,1)}
		{C(x,Y(x))}
	}{
		x^j-x+1-r
	}.
\end{equation}

Here,
\[
C(x,1)=
\left(r^i+r^{i-1}(r-1)\Phi_i(1)\right)x^j
+x(1-2r).
\]

Equations (\ref{series}) and (\ref{Fx1}) provide a complete characterization of the generating function \(F(x,1)\): the coefficients of the formal power series \(Y(x)\) are determined recursively by (\ref{series}), and the resulting series is substituted into (\ref{series}) to obtain the desired generating function.

As an illustrative example, consider the case \(q=2\), \(j=3\), and \(i=2\). In this setting, \(r=1\), and the kernel equation becomes
\[
Y(x)=1+xY(x)^2-x^3Y(x)^3.
\]
By applying recurrence (\ref{series}), we obtain
\[
\begin{aligned}
	Y(x)={}&1+x+2x^2+4x^3+9x^4\\
	&+21x^5+51x^6+127x^7+O(x^8).
\end{aligned}
\]

Moreover, since
\[
\Phi_2(y)=y+2,
\]
we have
\[
C(x,y)=x(y-2)+x^3(3-y-y^2).
\]
In particular,
\[
C(x,1)=x^3-x.
\]
Substituting these expressions into (\ref{Fx1}), and simplifying, yields
\[
F(x,1)=
\frac{1-Y(x)}
{x\left(Y(x)-2+x^2(3-Y(x)-Y(x)^2)\right)}.
\]
The first terms of the generating function are $1,3,10,29,85,244,702,2016, \ldots$, which is not recorded in \cite{OEIS}.

As a further example, consider the case \(q=3\), \(j=3\), and \(i=2\). In this case, \(r=2\), and the kernel equation becomes
\[
Y(x)=2+xY(x)^2-x^3Y(x)^3.
\]
By applying recurrence (\ref{series}), we obtain
\[
\begin{aligned}
	Y(x)={}&2+4x+16x^2+72x^3\\
	&+368x^4+2016x^5+11616x^6\\
	&+69376x^7+O(x^8).
\end{aligned}
\]

Moreover, since
\[
\Phi_2(y)=\frac{y+4}{2},
\]
we have
\[
C(x,y)=x(y-4)+x^3(12-2y-y^2).
\]
In particular,
\[
C(x,1)=-3x+9x^3.
\]
Consequently, substituting the above expressions into (\ref{Fx1}) yields
\[
F(x,1)=
\frac{
	-1+
	\displaystyle\frac{(2-Y(x))(-3x+9x^3)}
	{x(Y(x)-4)+x^3(12-2Y(x)-Y(x)^2)}
}{
	x^3-x-1
}.
\]
The first terms of the corresponding enumerating sequence are $1,5,31,192,1241, 8198,55162,376111,\ldots$, which is not recorded in \cite{OEIS}.

\section{Conclusions}

The main contribution of this work is related to a general framework for enumerating paths avoiding a set of forbidden patterns. Unlike approaches that rely on ad hoc constructions or on the specific structure of the forbidden patterns, our method is based on a systematic generating process that can be applied independently of the complexity and shape of the forbidden patterns. Although the generation of the paths may become increasingly complex as they grows in length, this does not affect the generality of the proposed approach. Indeed, rather than requiring an explicit description of all the paths avoiding the forbidden pattern, our method relies on the enumeration of a larger family of paths, together with a suitable labeling scheme that distinguishes ordinary and marked labels. The resulting cancellation mechanism makes it possible to recover the desired enumeration for a large family of paths.

A key feature of this framework is that the underlying succession rule does not depend on the particular shape of the forbidden patterns. Consequently, the proposed approach provides a unified enumeration strategy that applies to forbidden patterns of arbitrary length and structure, under the non-overlapping assumption considered in this work.

Some directions for further research should be considered. First, it would be interesting to investigate the asymptotic behaviour of the coefficients and to determine whether explicit asymptotic estimates can be obtained. Second, the possibility of deriving closed-form expressions for particular choices of the parameters deserves further investigation.

\section{Acknowledgment}
This work has been partially supported by the GNCS project.


\begin{thebibliography}{99}

\bibitem[FSV06]{FSV06} P. Flajolet, W. Szpankowski and B. Valle, Hidden word
statistics, Journal of the ACM, 53(1), 147--183, (2006).

\bibitem[S]{S} S. Saha et al., "Techniques used in string matching for network security," Int. J. Inf., Control Comput. Sci. 8(5), 884–887, (2014).

\bibitem[Pevzner]{Pevzner} Pevzner, P. (2000). Computational molecular biology: An algorithmic approach. MIT Press.

\bibitem[FS]{FS} P. Flajolet, R. Sedgewick (2009). Analytic combinatorics. Cambridge University Press.

\bibitem[Stanley]{Stanley} R. P. Stanley (2011). Enumerative combinatorics (2nd ed., Vol. 1). Cambridge University Press.

\bibitem[B]{B} Bilotta, S. (2017). Variable-length non-overlapping codes. IEEE Transactions on Information Theory, 63(10), 6530–6537.

\bibitem[BGPP]{BGPP} S. Bilotta, E. Grazzini, E. Pergola, R. Pinzani,\quad
\emph{Avoiding cross-bifix-free binary words}, \quad
Acta Inform.,\quad 50 (2013) 157--173.

\bibitem[BDPP99]{BDPP99} E. Barcucci, A. Del Lungo, E. Pergola and R.
Pinzani, \quad
\emph{ECO: a methodology for the Enumeration of Combinatorial
Objects}, \quad
J. Difference Equ. Appl., \quad 5 (1999) 435--490.

\bibitem[W95]{W95} J. West, \quad
\emph{Generating trees and the Catalan and Schröder numbers}, \quad
Discrete Math., \quad 146 (1995) 247--262.

\bibitem[W96]{W96} J. West, \quad
\emph{Generating trees and forbidden subsequences}, \quad
Discrete Math., \quad 157 (1996) 363--374.

\bibitem[SCH]{SCH} M. P. Sch\"{u}tzenberger, \emph{On context-free languages and push-down automata}. Information and Control 6, 246–264, (1963).

\bibitem[Kernel]{Kernel} C. Banderier, M. Bousquet-M\'elou,
A. Denise, P. Flajolet, D. Gardy, D. Gouyou-Beauchamps. Generating
functions for generating trees. \emph{Discrete Mathematics} 246
(2002) 29--55.

\bibitem[OEIS]{OEIS} OEIS Foundation, Inc. The On-Line Encyclopedia of Integer Sequences, 2026. Published
electronically at http://oeis.org.

% % % % % %  QUESTA SOTTO E' LA VECCHIA BIBLIOGRAFIA SU ACTA % % % % % % % % %

%\bibitem{AA02} A. Apostolico and M. Atallah, Compact recognizers of
%episode sequences, Information and Computation, 174(2), 180--192,
%(2002).
%
%\bibitem{BBGE04} S. Bacchelli, E. Barcucci, E. Grazzini, E.
%Pergola, Exhaustive generation of combinatorial objects by ECO,
%Acta Informatica, 40(8), 585--602, (2004).
%
%\bibitem{B07} D. Bajic, On Construction of Cross-Bifix-Free Kernel
%Sets, 2nd MCM COST 2100, TD(07) 237, Lisbon, Portugal, (2007).
%
%\bibitem{BD95} D. Bajic and D. Drajic, Duration of search for a fixed
%pattern in random data: Distribution function and variance,
%Electronics letters, 31(8), 631--632, (1995).
%
%\bibitem{BS04} D. Bajic and J. Stojanovic, Distributed Sequences and
%Search Process, IEEE International Conference on Communications,
%ICC2004 Paris, 514--518, (2004).
%
%\bibitem{genfun} C. Banderier, M. Bousquet-M\'elou,
%A. Denise, P. Flajolet, D. Gardy, D. Gouyou-Beauchamps. Generating
%functions for generating trees. \emph{Discrete Mathematics} 246
%(2002) 29--55.
%
%\bibitem{BDPP99} E. Barcucci, A. Del Lungo, E. Pergola and R.
%Pinzani, ECO: a methodology for the Enumeration of Combinatorial
%Objects, Journal of Difference Equations and Applications, 5,
%435--490, (1999).
%
%\bibitem{BGPP07} A. Bernini, E. Grazzini, E. Pergola, R. Pinzani,
%A general exhaustive generation algorithm for Gray structures,
%Acta Informatica, 44(5), 361--376, (2007).
%
%\bibitem{BMPP11} S. Bilotta, D. Merlini, E. Pergola and R.
%Pinzani, Binary words avoiding a pattern and marked succession
%rule. Proceedings of the International Conference on Lattice Path
%Combinatorics and Applications, Siena, (2010). Available at
%http://arxiv.org/abs/1103.5689.
%
%\bibitem{BPP11} S. Bilotta, E. Pergola and R. Pinzani, A new
%approach to cross-bifix-free sets, IEEE Transaction on Information
%Theory, 58(6), 4058--4063, (2012).
%
%\bibitem{C00} S. Corteel, S\'eries g\'en\'eratrices exponentielles
%pour les ECO-syst\`emes sign\'es, Proceedings of the 12-th
%International Conference on Formal Power Series and Algebraic
%Combinatorics, Moscow, (2000).
%
%\bibitem{FPPR03} L. Ferrari, E. Pergola, R. Pinzani and S.
%Rinaldi, Jumping succession rules and their generating functions,
%Discrete Mathematics, 271, 29--50, (2003).
%
%\bibitem{FSV06} P. Flajolet, W. Szpankowski and B. Valle, Hidden word
%statistics, Journal of the ACM, 53(1), 147--183, (2006).
%
%\bibitem{GO80} L.J. Guibas and M. Odlyzko, Long repetitive patterns
%in random sequences, Zeitschrift f\"{u}r
%Wahrscheinlichkeitstheorie, 53,  241--262, (1980).
%
%\bibitem{GO81} L.J. Guibas and M. Odlyzko, String overlaps, pattern
%matching, and nontransitive games, Journal of Combinatorial
%Theory, Series A, 30,  183--208, (1981).
%
%\bibitem{HN05} T. Harju and D. Nowotka, Counting bordered and
%primitive words with a fixed weight, Theoretical Computer Science,
%340, 273-279, (2005).
%
%\bibitem{KPR} K. H. Kim, M. S. Putcha and F. W. Roush, some
%combinatorial properties of free semigroups, J. London Math. Soc.
%(2) 16, 397--402, (1977).
%
%\bibitem{KS94} S. Kumar and E.H. Spafford, A pattern matching model
%for misuse intrusion detection, In Computer Security, 11--21,
%(1994).
%
%\bibitem{MSV00} D. Merlini, R. Sprugnoli and M. C. Verri, An Algebra for proper generating
%tree, In Algorithms, trees, combinatorics and probabilities,
%Trends in Mathematics, Mathematics and Computer Science, 127--139,
%(2000).
%
%\bibitem{N73} P. T. Nielsen, On the Expected Duration of a Search
%for a Fixed Pattern in Random Data, IEEE Trans. Inform. Theory,
%IT-29, 702--704, (1973).
%
%\bibitem{N73_1} P. T. Nielsen, A Note on Bifix-Free Sequences,
%IEEE Trans. Inform. Theory, IT-29, 704-706, (1973).
%
%\bibitem{RFPGP00} I. Rigoutsos, A. Floratos, L. Parida, Y. Gao and D.
%Platt, The emergence of pattern discovery techniques in
%computational biology, Metabolic Engineering, 2, 159--177, (2000).
%
%\bibitem{SF95} R. Sedgewick and P. Flajolet, An Introduction to the
%Analysis of Algorithms, Chapman-Hall, London (1995).
%
%\bibitem{Wat95} M. Waterman, Introduction to Computational
%Biology, Addison-Wesley, Reading, MA (1995).

\end{thebibliography}
\end{document}